\documentclass[aps,onecolumn,nofootinbib,floatfix]{revtex4}

\usepackage{color,amsmath,amssymb,graphicx,latexsym,subfigure}

\usepackage{multirow}
\usepackage{ulem}
\usepackage{subcaption}

\usepackage{float}
\usepackage{booktabs}
\usepackage{threeparttable}
\usepackage[colorlinks,linkcolor=green, anchorcolor=green,citecolor=green]{hyperref}
\usepackage{ulem,soul}
\usepackage{xcolor}

\newcommand{\be}{\begin{equation}}
	\newcommand{\ee}{\end{equation}}
\newcommand{\ba}{\begin{eqnarray}}
	\newcommand{\ea}{\end{eqnarray}}

\newcommand{\gsim}{\mathrel{\hbox{\rlap{\lower.55ex \hbox {$\sim$}}
			\kern-.3em \raise.4ex \hbox{$>$}}}}
\newcommand{\lsim}{\mathrel{\hbox{\rlap{\lower.55ex \hbox {$\sim$}}
			\kern-.3em \raise.4ex \hbox{$<$}}}}

\makeatletter
\def\section{\@startsection {section}{1}{\z@}%
	{-3.5ex \@plus -1ex \@minus -.2ex}%
	{2.3ex \@plus.2ex}%
	{\normalfont\bfseries\boldmath\rightskip\z@}}
\makeatother

\hypersetup{colorlinks=true,
	breaklinks=true,
	pdfstartview=Fit,
	linkcolor=blue,
	citecolor=blue,
	urlcolor=blue}

\begin{document}
\hfill  USTC-ICTS/PCFT-26-83

\title{A revisit on the irregular universe in Nieh-Yan modified teleparallel gravity}

\author{Yuxuan Kang}
\email{yxkang@mail.ustc.edu.cn}
\author{Mingzhe Li}
\email{limz@ustc.edu.cn}
\affiliation{Interdisciplinary Center for Theoretical Study, University of Science and Technology of China, Hefei, Anhui 230026, China}
\affiliation{Peng Huanwu Center for Fundamental Theory, Hefei, Anhui 230026, China}

\begin{abstract}
The Nieh-Yan modified teleparallel gravity extends the general relativity equivalent model by introducing a coupling between the Nieh-Yan density and an axion-like field within the framework of teleparallel gravity. It predicts parity violations in gravitational waves while avoiding the pathologies inherent in other parity-violating gravity models. The applications of this model to cosmology have been investigated extensively, but most of them are based on a strong assumption about the background solution of the universe: both the metric and the affine connection are homogeneous and isotropic. Little attention has been given to the so-called irregular universe solution which relaxes the high symmetry requirement on the affine connection. One irregular universe was obtained in [M. Li and H. Rao, Phys. Lett. B 841 (2023) 137929], where the affine connection relies explicitly on a fixed spatial vector which breaks the symmetry of translation along itself and breaks the spherical symmetry into the axial symmetry around it. More importantly, the cosmological perturbations in this irregular universe exhibit an interesting feature: a mixing between the scalar and tensor perturbations at the linear level. In this paper we revisit the problem of irregular universe in the Nieh-Yan modified teleparallel gravity. We obtain a branch of irregular universe solutions that generalizes the solution of Li and Rao. We further apply the irregular universe to an inflation model with step-like feature in the potential. We find that both the scalar and tensor perturbations are enhanced, and peaked in the power spectra at small scales. The enhanced tensor power spectra result in a strongly chiral stochastic gravitational wave background that is potentially detectable by the LISA-Taiji network, while the enhanced scalar power spectrum can lead to a significant abundance of primordial black holes.

\end{abstract}
\maketitle

\section{Introduction}

In recent years, parity violations in gravity have attracted many attentions, stimulated by the developments of experiments on the gravitational waves (GWs) \cite{LIGOScientific:2016aoc,LIGOScientific:2017vwq} and the cosmic microwave background (CMB) polarizations \cite{Li:2017drr,CMB-S4:2020lpa,Planck:2019nip,BICEP:2021xfz}. 
An extensively studied theoretical model which predicts parity violation in gravity is the so-called Chern-Simons modified general relativity (GR) \cite{Jackiw:2003pm,Alexander:2009tp}. In its  dynamical version, this model modifies GR by introducing a gravitational Chern-Simons term coupled with an axion-like field into the action. If the axion-like field has a non-trivial background, this coupling creates a difference between the amplitudes of the left- and right-handed circular polarization modes of GWs, labeling parity violation in the gravity sector.
This model, however, suffers from the problem of vacuum instability because one of the circular polarization modes of GWs will unavoidably become a ghost at sufficiently high frequencies \cite{Dyda:2012rj}. Subsequent extensions to this model~\cite{Crisostomi:2017ugk,Gao:2019liu,Zhao:2019xmm} fail to circumvent this difficulty, as the same pathology persists at high energy scales~\cite{Bartolo:2020gsh}. It seems that the ghost instability is inherent in the parity-violating gravity models within the framework of Riemannian geometry. 

To have a consistent parity-violating gravity model, the so-called Nieh-Yan modified teleparallel gravity (NYTG) ~\cite{Li:2020xjt,Li:2021wij} has been proposed within the framework of teleparallel geometry in which the curvature and nonmetricity vanish while gravitation is attributed to the spacetime torsion~\cite{Aldrovandi:2013wha,Bahamonde:2021gfp}. A teleparallel model equivalent to GR can be constructed \cite{Maluf:2013gaa}. Very similar to the modification of Chern-Simons model to GR, the NYTG model modifies the GR equivalent teleparallel gravity (TG) by introducing a direct coupling between the Nieh-Yan density and an axion-like field into the action. The Nieh-Yan density~\cite{Nieh:1981ww} is a parity-odd, four dimensional topological invariant with torsion and can be written as a total derivative. The introduced coupling preserves the shift symmetry of the axion-like field and breaks parity symmetry at the non-trivial background of the axion-like field. Studies showed that the NYTG model predicts different propagating velocities for the left- and right-handed polarization modes of GWs, a phenomenon dubbed velocity birefringence and a signal of parity violation~\cite{Li:2020xjt,Li:2021wij}. More importantly, in Refs.~\cite{Li:2020xjt,Li:2021wij} this model was found to be ghost free, and avoid the pathologies inherent in other parity-violating gravity models.

Since its proposal, NYTG model has been investigated in many gravitational and cosmological contexts. The parametrized post-Newtonian (PPN) analysis of this model showed that its PPN parameters coincide with those of GR and are thus consistent with Solar System tests \cite{Rao:2021azn}. An upper bound on the parameters of NYTG model has been obtained from the analysis of GW data from the LIGO/Virgo Collaboration \cite{Wu:2021ndf}. In addition, this model has been used to investigate Landau damping of GWs in collisionless media and the generation of circular polarization through GW scattering by axion domain walls \cite{Bombacigno:2022naf,Soda:2025tos}. In cosmology, the NYTG model has been used to study the generation of chiral primordial GWs during inflation and their potential role in explaining the nano-Hertz stochastic GW background reported by pulsar timing arrays (PTA) \cite{Cai:2021uup,Fu:2023aab}. More recently, the NYTG model was applied to construct single fluid or single scalar field quintom dark energy models that allow the equation of state to cross the cosmological constant boundary $w=-1$ without introducing instabilities \cite{Kang:2026vqj}. For further applications of NYTG model, see Refs.\cite{Xu:2024kwy,Su:2025nkl,Jiang:2024woi}.

Most cosmological applications of NYTG model are based on a strong assumption about the background solution of the universe: both the metric and the affine connection are homogeneous and isotropic. We refer to the background solution under this strong symmetry requirement as the ``regular universe". Such symmetry requirement are also widely adopted in other TG models~\cite{Hohmann:2019nat,Myrzakulov:2010vz,Hohmann:2022wrk,Coley:2022qug}. However, the cosmological principle only impose the requirements of homogeneity and isotropy on the background metric. In GR, since the Levi-Civita connection is uniquely determined by the metric, it is automatically homogeneous and isotropic. In contrast, the affine connection in TG is independent of the metric, so imposing any symmetry requirement on the metric does not automatically bring the same requirement on the affine connection. We refer to the universe in which the metric is homogeneous and isotropic but the affine connection is not so highly symmetric as an irregular universe. 
So far, the irregular universe in NYTG has been studied only in Ref.~\cite{Li:2023fto}. In that work, the background affine connection relies explicitly on a fixed spatial vector, thereby breaking the translational symmetry along this vector and breaking the full rotational symmetry to the axial symmetry around it. Although the background evolution remains identical to that in GR, a cosmological perturbation analysis reveals a mixing between the scalar and tensor perturbations at the linear level. These have also been applied to slow-roll inflation in Ref.~\cite{Li:2023fto}, where the chiral primordial GWs and non-vanishing scalar-tensor correlation functions were found. Since there are few studies on the irregular universe, it is natural to ask whether NYTG model admits other irregular universe solutions beyond the one found in Ref.\cite{Li:2023fto}. 

In this paper, we revisit the problem of irregular universe in the NYTG model. We find a branch of irregular universe solutions, generalizing the result of Ref.\cite{Li:2023fto}. Within this branch we focus on a specific new solution which is physically inequivalent to the one obtained in Ref.\cite{Li:2023fto}. The theory of cosmological perturbations around this irregular universe also presents a mixing between the scalar and tensor perturbations at the linear level, similar to previous results. This will lead to the conversions between scalar perturbation and tensor perturbations at the linear order. We further apply this irregular universe to the inflation model with a step-like feature in the potential, where the axion-like field plays the role of the inflaton. We show that during inflation one of the circular polarization modes of tensor perturbations gets enhanced through a tachyonic instability, then transfers the enhancement to the scalar perturbation through the scalar-tensor mixing and subsequently to the tensor mode with the opposite circular polarization. Consequently, both scalar and tensor power spectra are significantly enhanced at small scales. Focusing on linear tensor perturbations, we find that the enhanced tensor power spectra give rise to a strongly chiral stochastic GW background that is potentially detectable by the LISA-Taiji network \cite{LISA:2017pwj,Ruan:2018tsw,Orlando:2020oko,Seto:2020zxw}. Meanwhile, the enhanced scalar perturbation leads to a substantial primordial black hole (PBH) abundance that can account for a significant fraction of dark matter in the universe.

This paper is organized as follows. In Sec.~\ref{II}, we briefly review the NYTG model, together with the relevant Lorentz transformations. In Sec.~\ref{III}, we revisit the irregular universe in the NYTG model, obtain a branch of solutions generalizing that of Ref.~\cite{Li:2023fto}, and identify a new solution that is physically inequivalent to the previous one.  In Sec.~\ref{IV}, we study the theory of cosmological perturbations around this irregular universe. In Sec.~\ref{V}, we apply this irregular universe to an inflation model with a step-like feature
in the potential and investigate the resulting primordial power spectra as well as the associated stochastic GW background and PBH formation. Finally, we summarize our results in Sec.~\ref{VI}. 

Throughout this paper, we adopt the unit of $8\pi G=1$ and use the metric signature $\{-,+,+,+\}$, this is different from the convention taken in Ref.\cite{Li:2023fto}. We denote the Levi-Civita connection and the corresponding covariant derivative by $\mathring{\Gamma}^\rho{}_{\mu\nu}$ and $\mathring{\nabla}$ respectively, distinguishing from the original affine connection $\Gamma^\rho{}_{\mu\nu}$ and the associated covariant derivative $\nabla$. The Levi-Civita tensor is defined as $\varepsilon_{\mu\nu\rho\sigma}=\sqrt{-g}\,\epsilon_{\mu\nu\rho\sigma}$, where $\epsilon_{\mu\nu\rho\sigma}$ denotes the totally antisymmetric symbol satisfying $\epsilon_{0123}=-\epsilon^{0123}=1$ and $\epsilon_{0ijk}=\epsilon_{ijk}=\epsilon^{ijk}$.

\section{NYTG Model and Lorentz Transformations}\label{II}

\subsection{NYTG model}

TG provides a different picture for gravitation, in which spacetime is endowed with a metric $g_{\mu\nu}$ and affine connection $\Gamma^{\rho}_{\phantom{1}\mu\nu}$ satisfying the teleparallel constraints ${R}^{\rho}_{~\sigma\mu\nu}=0,\,\,{\nabla}_{\rho}g_{\mu\nu}=0\,$. Therefore, the gravity is manifested by the torsion tensor  $T^\rho_{\phantom{1}\mu\nu}=2\Gamma^\rho_{\phantom{1}[\mu\nu]}$ instead of the curvature. A convenient description of the TG theory is provided by the tetrad $ e^A_{\phantom{1}\mu}$ and the spin connection $\omega^A_{\phantom{1}B\mu}$, so that the metric tensor and the affine connection can be constructed through the following relations,
\begin{equation}
	g_{\mu\nu}=\eta_{AB}e^{A}_{\phantom{1}\mu}e^{B}_{\phantom{1}\nu}\,,
	\qquad
	\Gamma^{\rho}_{\phantom{1}\mu\nu}
	=e_{A}^{\phantom{1}\rho}
	\left(
	\partial_{\mu}e^{A}_{\phantom{1}\nu}
	+\omega^{A}_{\phantom{1}B\mu}e^{B}_{\phantom{1}\nu}
	\right)\,,
\end{equation}
where $A,B=0,1,2,3$ denote local Lorentz indices, and $\eta_{AB}$ is the Minkowski metric. However, the spin connection is not yet the fundamental variable. The teleparallelism constraint ${R}^{\rho}_{~\sigma\mu\nu}=0$ implies that the spin connection can be generally expressed as
\begin{equation}\label{spinconnection}
	\omega^A_{\phantom{1}B\mu}=\Lambda^A_{\phantom{1}C}\partial_\mu{\left(\Lambda^{-1}\right)}^C_{\phantom{1}B}\,,
\end{equation}
where $\Lambda^A_{\phantom{1}B}(x)$ is an arbitrary position dependent Lorentz matrix satisfying $\eta_{AB}\Lambda^A_{\phantom{1}C}\Lambda^B_{\phantom{1}D}=\eta_{CD}$. Consequently, we may consider the tetrad $ e^A_{\phantom{1}\mu}$ and the Lorentz matrix $\Lambda^A_{\phantom{1}B}$ as the building blocks of TG theory.

Within the framework of TG, the model equivalent to GR is determined by the following action
\begin{equation}\label{tegraction}
	S_{}=-\int d^4 x \, \| e\|\frac{\mathbb{T}}{2}=-\int d^4 x \, \| e\|\left( \frac{1}{8}\,T_{\rho \mu \nu}T^{\rho \mu \nu}+\frac{1}{4}\,T_{\rho \mu \nu}T^{\nu \mu \rho}-\frac{1}{2}\,T_\mu T^\mu\right)\,,
\end{equation}
where $T_{\mu}=T^{\sigma}_{\phantom{1}\mu\sigma}$ and $ \| e\|=\sqrt{-g}$ is the determinant of the tetrad. The torsion scalar $\mathbb{T}$ is related to the Ricci scalar through the identity 
\begin{equation}\label{tegrid}
	-\mathring{R}=\mathbb{T}+2\mathring{\nabla}_\mu T^\mu\,.
\end{equation}
Since the last term is a total divergence, this model leads to the same equations of motion as GR. A parity-violating extension of the GR equivalent TG model can be constructed by coupling an axion-like field $\phi$ to the Nieh-Yan density $T_{\lambda\mu\nu}\tilde{T}^{\lambda\mu\nu}=(1/2)\varepsilon^{\mu\nu\rho\sigma} T^\lambda_{\phantom{1}\mu\nu}T_{\lambda\rho\sigma}\,$, this leads to the NYTG model \cite{Li:2020xjt,Li:2021wij}. This model provides a realization of parity violation without introducing ghost or Ostrogradsky instabilities. Including the dynamics of the axion-like field and other matter components, the full action of NYTG model takes the following form:
\begin{equation}\label{nytgaction}
 	\begin{aligned}
 		S_{\rm NYTG}&=-\int d^4 x \, \| e\|\left(\frac{\mathbb{T}}{2}+\frac{c}{4}\,\phi\, T_{\lambda\mu\nu}\tilde{T}^{\lambda\mu\nu}\right)+S_{_\phi}+S_m\\
 		&=-\int d^4 x \, \| e\|\left[\frac{\mathbb{T}}{2}+\frac{c}{8}\phi\,\varepsilon^{\mu\nu\rho\sigma} T^\lambda_{\phantom{1}\mu\nu}T_{\lambda\rho\sigma}+\frac{1}{2}\nabla_\mu\phi\nabla^\mu\phi+V(\phi)\right]+S_m\, ,
 	\end{aligned}
\end{equation}
where $c$ is the coupling constant and $S_m$ is the action for other matter components, which are assumed to be minimally coupled to spacetime through the tetrad. 

\subsection{Lorentz transformations in the NYTG model}

Like most modified TG theories, the NYTG model is invariant under diffeomorphisms and local Lorentz transformations (LLTs). Under an LLT, the tetrad and the spin connection change simultaneously as
\begin{equation}\label{lltomega}
	\widetilde{e}^{A}_{\phantom{1}\mu}=L^{A}_{\phantom{1}B}\,e^{B}_{\phantom{1}\mu}\,,\qquad \widetilde{\omega}^A_{\phantom{1}B\mu}=L^{A}_{\phantom{1}C}\,\omega^C_{\phantom{1}D\mu}\,\left( L^{-1}\right) ^{D}_{\phantom{1}B}+L^{A}_{\phantom{1}C}\,\partial_\mu\left( L^{-1}\right) ^C_{\phantom{1}B}\,,
\end{equation}
where $L^{A}_{\phantom{1}B}=L^A_{\phantom{1}B}(x)$ is also an arbitrary LLT matrix, the same function as  $\Lambda^A_{\phantom{1}B}(x)$ mentioned in Eq. (\ref{spinconnection}). As usual, we use two different notations. $\Lambda^{A}_{\phantom{1}B}(x)$ is used to parametrize the spin connection as in Eq.~\eqref{spinconnection}, while  $L^A_{\phantom{1}B}(x)$ denotes further LLT from given ${e}^{A}_{\phantom{1}\mu}$ and ${\omega}^A_{\phantom{1}B\mu}$. The metric $g_{\mu\nu}$ and the affine connection $\Gamma^{\rho}_{\phantom{1}\mu\nu}$ are invariant under LLTs, and so is the action \eqref{nytgaction}.
Furthermore, with Eq.~\eqref{spinconnection}, the same LLT can be equivalently expressed as transformations of the tetrad and the Lorentz matrix $\Lambda^{A}_{\phantom{1}B}(x)$:
\begin{equation}\label{lltlambda}
	\widetilde{e}^{A}_{\phantom{1}\mu} =L^{A}_{\phantom{1}B}\,e^{B}_{\phantom{1}\mu}\,,\qquad \widetilde{\Lambda}^A_{\phantom{1}B}=L^A_{\phantom{1}C}\,\Lambda^C_{\phantom{1}B}\,.
\end{equation}

Besides the LLT discussed above, the NYTG model also admits an additional class of Lorentz transformations that leave the physical content unchanged. To identify this, it is useful to start from the GR equivalent TG sector of the NYTG action. In GR equivalent TG, since the Ricci scalar $\mathring{R}$ depends only on the metric, the identity (\ref{tegrid}) implies that, with the tetrad fixed, a change of the spin connection affects the action only through a boundary term. Therefore, the Lorentz transformation
\begin{equation}\label{llttegr}
	\widetilde{e}^{A}_{\phantom{1}\mu}=e^{A}_{\phantom{1}\mu}\,,\qquad \widetilde{\Lambda}^A_{\phantom{1}B}=L^A_{\phantom{1}C}(x)\,\Lambda^C_{\phantom{1}B}\,.
\end{equation}
relates physically equivalent descriptions. 

In general, the full NYTG action is not invariant under an arbitrary transformation of the form (\ref{llttegr}). Nevertheless, a restricted class of such transformations leaves the action invariant, as can be seen by integrating the Nieh-Yan coupling term by parts,
\begin{equation}\label{nyaction}
	\begin{aligned}
		S_{\rm NY}&=-\int d^4 x \, \| e\|\frac{c}{8}\phi\,\varepsilon^{\mu\nu\rho\sigma} T^\lambda_{\phantom{1}\mu\nu}T_{\lambda\rho\sigma}\\
		&= \frac{1}{2} \int d^4 x \, c \, \eta_{AB}\, \epsilon^{\mu\nu\rho\sigma}\partial_{\mu}\phi \,E^A_{\phantom{1}\nu}\partial_{\rho}\,E^B_{\phantom{1}\sigma}\,,
	\end{aligned}
\end{equation}
where $E^A_{\phantom{1}\nu}= \left(\Lambda^{-1}\right)^A_{\phantom{1}C}e^C_{\phantom{1}\nu}$ and it is invariant under the LLT (\ref{lltlambda}). It can be shown that the Nieh-Yan coupling term is invariant under the transformation
\begin{equation}\label{llte}
	\widetilde{E}^A_{\phantom{1}\nu}=L^A_{\phantom{1}B}(\phi)E^B_{\phantom{1}\nu}\,,
\end{equation}
where $L^A_{\phantom{1}B}(\phi)$ is Lorentz matrix whose spacetime dependence arises only through the axion-like field $\phi$. Owing to the LLT (\ref{lltlambda}), the transformation (\ref{llte}) can come entirely from the Lorentz matrix $\Lambda^{A}{}_{B}$ while keeping the tetrad fixed. The resulting transformation takes the form
\begin{equation}\label{lltnytg}
	\widetilde{e}^{A}_{\phantom{1}\mu}=e^{A}_{\phantom{1}\mu}\,,\qquad \widetilde{\Lambda}^A_{\phantom{1}B}=\mathbb{L}^A_{\phantom{1}C}\,\Lambda^C_{\phantom{1}B}\,,
\end{equation}
where $\mathbb{L}^A_{\phantom{1}C}=\Lambda^A_{\phantom{1}M}\left[ L^{-1}(\phi)\right] ^M_{\phantom{1}N}(\Lambda^{-1})^N_{\phantom{1}C}$ is also a Lorentz transformation matrix. Under the additional Lorentz transformation \eqref{lltnytg}, the action of the NYTG model is invariant. Consequently, this transformation leaves the physical content unchanged.

\section{Irregular cosmological backgrounds}\label{III}

\subsection{The irregular universe}
The spacetime considered in this work is a spatially flat Friedmann--Robertson--Walker (FRW) universe, with the line element
\begin{equation}\label{frwmetric}
	ds^2=a^2(\eta)\left(-d\eta^2+\delta_{ij}dx^i dx^j\right)\,,
\end{equation}
where $a(\eta)$ is the scale factor and $\eta$ denotes the conformal time. The cosmological principle implies the existence of six Killing vector fields: three generating spatial translations and the remaining three generating spatial rotations. In the spatially flat FRW universe, these six vector fields $\{\xi_{N}^{\mu}, N = 1, \dots, 6\}$ can be written as
\begin{equation}\label{frwkillingvector}
	\xi^{\mu}_{I}=\delta^{\mu}_{\,I}\, ,\quad
	\xi^{\mu}_{I+3}=\epsilon_{Ijk}\delta^{\mu}_{\,j}x^{k}\,,\qquad I=1,2,3\,.
\end{equation}
One can directly verify that they satisfy
\begin{equation}\label{liederivativeg}
	\mathcal{L}_{\xi_N}g_{\mu\nu}=0\,,
\end{equation}
where $\mathcal{L}_{\xi_N}$ denotes the Lie derivative along $\xi_N^\mu$. This confirms that they are indeed Killing vector fields of the spatially flat FRW metric. 
In GR, the connection is uniquely determined by metric as the Levi-Civita connection $\mathring{\Gamma}^{\rho}_{\phantom{1}\mu\nu}$. Accordingly, Eq.(\ref{liederivativeg}) implies $\mathcal{L}_{\xi_N}\mathring{\Gamma}^{\rho}_{\phantom{1}\mu\nu}=0$. Therefore, the symmetry of the Levi-Civita connection follows directly from that of the FRW metric.

In contrast, the affine connection $\Gamma^{\rho}_{\phantom{1}\mu\nu}$ in TG theory does not depend on the metric, any constraint on it should be put additionally. In most cosmological applications of TG models, both the metric and the affine connection of the background are assumed to be homogeneous and isotropic:
\begin{equation}\label{regularsolution}
	\mathcal{L}_{\xi_N}g_{\mu\nu}=0\,,\quad \mathcal{L}_{\xi_N}\Gamma^{\rho}_{\phantom{1}\mu\nu}={\nabla}_{\mu}{\nabla}_{\nu}\,\xi^{\rho}_{N}
	-{\nabla}_{\mu}\left( {T}^{\rho}_{\phantom{1}\nu\sigma}\,\xi^{\sigma}_{N}\right)=0\,.
\end{equation}
The solution under such strong symmetry requirements is referred to as the regular universe. However, the cosmological principle, as supported by current observations, imposes homogeneity and isotropy only on the metric, and says nothing about metric-independent affine connection. Hence, the so-called irregular universe solutions, which also meet the physical requirements, are allowed in TG models. In an irregular universe the metric satisfies Eq.(\ref{liederivativeg}), but the affine connection is not so highly symmetric, this means 
\begin{equation}
	\mathcal{L}_{\xi_N}\Gamma^{\rho}_{\phantom{1}\mu\nu} \neq 0\,,
\end{equation}
for at least one of the Killing vector fields. The irregular universe got little attention in the literature. In NYTG model, it has been only studied in Ref.\cite{Li:2023fto}. 

\subsection{Irregular cosmological background in the NYTG model}

We now revisit the irregular universe in the NYTG model and derive a branch of solutions that generalizes the one obtained in Ref.\cite{Li:2023fto}. Within this branch we focus on a specific new solution that is physically inequivalent to the previous one.  Variation of the action (\ref{nytgaction}) with respect to the tetrad
$e^{A}_{\phantom{1}\mu}$ and the Lorentz matrix $\Lambda^{A}_{\phantom{1}B}$ gives 
\begin{align}
	\mathring{G}^{\mu\nu}+N^{\mu\nu}&=T_m^{\mu\nu}+T_{\phi}^{\mu\nu}\,,\label{eomG}\\
	N^{[\mu\nu]}&=0\,\label{eomN}\,.
\end{align}
Here,  $N^{\mu\nu}=\left( c/2\right)  \,\varepsilon^{\mu\lambda\rho\sigma}\partial_\lambda\phi T^\nu_{\phantom{1}\rho\sigma}$ is the contribution arising from the Nieh-Yan coupling, while  $\mathring{G}^{\mu\nu}$ is the Einstein tensors. The quantities   $T_m^{\mu\nu}$ and $T_{\phi}^{\mu\nu}$ are the energy-momentum tensor of other matter and the scalar field, respectively. The equation obtained by varying the action with respect to the Lorentz matrix, Eq.(\ref{eomN}), is not independent of Eq.(\ref{eomG}). In fact, Eq.(\ref{eomN}) follows directly from the antisymmetric part of Eq.(\ref{eomG}). This relation originates from the local Lorentz invariance of the model, as demonstrated in Ref.\cite{Li:2021wij}. 

The scalar field on the background is the function of conformal time, i.e., $\phi=\phi(\eta)$. Owing to the LLT \eqref{lltlambda}, the background tetrad can be brought to the diagonal form $e^A{}_\mu=a(\eta)\delta^A_{\,\mu}$. With the background tetrad fixed in this form, the spin connections can be decomposed as follows~\cite{Li:2023fto}: 
\begin{equation}
	\begin{aligned}
		&\omega^{0}_{\phantom{1}i0}=\mathcal{U}_{i}\,,\quad\omega^{i}_{\phantom{1}jk}=\Sigma\epsilon_{ijk}+\epsilon_{ijl}\Sigma_{kl}+\Sigma_{i}\delta_{jk}-\Sigma_{j}\delta_{ik}\,,\\
		&\omega^{i}_{\phantom{1}j0}=\epsilon_{ijk}\mathcal{W}_{k}\,,\quad
		\omega^{0}_{\phantom{1}ij}=\sigma\delta_{ij}+\sigma_{ij}+\epsilon_{ijk}\sigma_{k}\,,
	\end{aligned}
\end{equation}
where $\sigma_{ij}$ and $\Sigma_{ij}$ are both symmetric and traceless. The spin connections given above satisfy $\omega_{AB\mu}=-\omega_{BA\mu}$ due to the teleparallel constraint $\nabla_{\rho}g_{\mu\nu}=0$. 

Substituting the background scalar field, tetrad and spin connection into the equations of motion,  Eqs.\eqref{eomG} and \eqref{eomN}, and imposing the teleparallel constraint  $R^{\rho}_{\phantom{1}\sigma\mu\nu}=0$, we find that $N^{\mu\nu}$ vanishes on the background. Furthermore, the spin connections can be reduced to
\begin{equation}
	\omega^0_{\phantom{1}i0}=\mathcal{U}_i\,,\quad \omega^i_{\phantom{1}jk}=0\,,\quad\omega^i_{\phantom{1}j0}=\epsilon_{ijk} \mathcal{W}_k\,, \quad\omega^0_{\phantom{1}ij}=S_{ij}\,,
\end{equation}
where $S_{ij}\equiv\sigma\delta_{ij}+\sigma_{ij}$, and the remaining quantities $\,\mathcal{U}_i$, $\mathcal{W}_i$, and $S_{ij}$ satisfy the following equations as a consequence of the teleparallel constraint $R^{\rho}_{\phantom{1}\sigma\mu\nu}=0$ :
\begin{subequations}\label{ircosntrant}
	\begin{align}
		&S_{ij}'-\partial_j\mathcal{U}_i+\epsilon_{ikl}S_{jk}\mathcal{W}_l=0\,,\label{ircosntrant1}\\
		&\partial_j\mathcal{W}_i+\epsilon_{ikl}S_{jk}\,\mathcal{U}_l=0\,,\label{ircosntrant2}\\
		&\epsilon_{ikl}\partial_kS_{lj}=0\,,\label{ircosntrant3}\\
		&\epsilon_{inm}S_{jn}S_{km}=0\,.\label{ircosntrant4}
	\end{align}
\end{subequations}

To obtain an explicit solution, we introduce the spatial vector $\vec{S}_j$ for each fixed $j$. The components of $\vec{S}_j$ are defined by $(\vec{S}_j)_i\equiv S_{ij}$. The constraint \eqref{ircosntrant3} can be written as $\nabla\times\vec{S}_j=0$. Since $S_{ij}$ is symmetric, it can be expressed in the following form:
\begin{equation}
	S_{ij}=\partial_i\partial_j\Psi,
\end{equation}
where $\Psi=\Psi(\eta,\vec x)$ is a arbitrary smooth function. In addition, the last equation can be written as $\vec{S}_j\times\vec{S}_k=0$, 
which implies that any two columns of $S_{ij}$ are parallel. Therefore, the rank of $S_{ij}$ is at most one. In the case $\mathrm{rank}(S_{ij})=0$, we have $S_{ij}=0$ identically, and the first two constraints in Eqs.\eqref{ircosntrant} imply that $\mathcal{U}_i$ and $\mathcal{W}_i$ are functions only of conformal time. Such a solution corresponds to $\omega^A{}_{Bi}=0$ with $\omega^A{}_{B0}$ depending only on conformal time. According to Ref.\cite{Li:2023fto}, it can be related to $e^A{}_\mu=a(\eta)\delta^A{}_\mu$ and $\omega^A{}_{B\mu}=0$ through the additional Lorentz transformation \eqref{lltnytg}. Therefore, the case $\mathrm{rank}(S_{ij})=0$ can be related to the regular universe, and we focus on the case $\mathrm{rank}(S_{ij})=1$ in the following.

In the case $\mathrm{rank}(S_{ij})=1$, there exists at least one nonzero diagonal element of $S_{ij}$. We denote this nonzero element by $S_{aa}$, with no summation over $a$, and define
\begin{equation}\label{vf}
	v_i(\eta,\vec x)\equiv \frac{S_{ia}}{S_{aa}}=  \frac{\partial_i\partial_a\Psi}{\partial_a\partial_a\Psi}\,, \qquad f(\eta,\vec x)\equiv S_{aa}=\partial_a\partial_a\Psi\,,
\end{equation}
so that $v_a=1$ by definition. Since all its $2\times 2$ minors vanish, $S_{ij}$ then reduces to
\begin{equation}\label{Sij}
	S_{ij}(\eta,\vec{x})=v_i(\eta,\vec{x})v_j(\eta,\vec{x})\,f(\eta,\vec{x})\,.
\end{equation}

One branch of solutions is obtained by setting $\mathcal{W}_i=0$. Combining this condition with the expression for $S_{ij}$ in Eq.~\eqref{Sij}, we find that the constraint \eqref{ircosntrant2} yields $\vec{S}_j \times \vec{\mathcal{U}}=0$, where $(\vec{\mathcal{U}})_i=\mathcal{U}_i$. Therefore, $\vec{\mathcal{U}}$ is parallel to $\vec{v}$ and has the following form
\begin{equation}
	\mathcal{U}_i(\eta,\vec{x})=v_i(\eta,\vec{x}) h(\eta,\vec{x})\,,
\end{equation}
where $h(\eta,\vec{x})$ is a arbitrary smooth function. To obtain a simple solution, we further take $v_i$  to be a constant spatial vector. Together with the definition of $v_i$ given in \eqref{vf}, one can directly find that $\partial_i(\partial_a\Psi)$ is proportional to $v_i$. Consequently, $\partial_a\Psi$ depends on the spatial coordinates only through $s\equiv v_ix^i$, so we can write $\partial_a\Psi=\chi(\eta,s)$. Since $v_a=1$, we obtain $f=\chi_{,s}$ and $S_{ij}=v_iv_j\chi_{,s}(\eta,s)$. Substituting the expression of $S_{ij}$ into the constraint \eqref{ircosntrant1}, we have
\begin{equation}
	h(\eta,\vec{x})=h(\eta,s)=\chi_{,\eta}(\eta,s)+C(\eta)\,,\quad s=v_ix^i\,.
\end{equation} 
Since the arbitrary function $C(\eta)$ can be absorbed into a redefinition of $\chi\,$, leaving $S_{ij}$ unchanged, we can set $C(\eta)=0$ without loss of generality. Finally, in the branch $\mathcal{W}_i=0$ with constant $v_i$, we obtain 
\begin{equation}
	S_{ij}(\eta,\vec{x})=v_i v_j\,\chi_{,s}(\eta,s)\,,\qquad
	\mathcal{U}_i(\eta,\vec{x})=v_i\,\chi_{,\eta}(\eta,s)\,,\qquad
	\mathcal{W}_i(\eta,\vec{x})=0\,.
\end{equation}
One can also consider other cases with non-constant  $v_i$ or $\mathcal{W}_i\neq0$, which may lead to more complicated solutions.

The irregular universe background solution in Ref.~\cite{Li:2023fto} is recovered by simply taking $\chi$ to be separable in $\eta$ and $s$, i.e., $\chi(\eta,s)=f(\eta)F(s)$, with the further choice of $F(s)=s$ in their subsequent analysis of cosmological perturbations. The branch of solutions obtained here thus generalizes the previously known one. In this paper, we focus on the case where $\chi_{,s}(\eta,s)$ is non-separable in $\eta$ and $s$, without specifying its explicit form. It is straightforward to verify that this solution satisfies all four constraint in Eqs.(\ref{ircosntrant}). Consequently, the corresponding tetrad and spin connection are
\begin{equation}\label{irbackground}
	\begin{aligned}
		&e^A_{\phantom{1}\mu}=a(\eta)\delta^A_{\,\mu}\,,\\
		&\omega^i_{\phantom{1}00}
		=\omega^0_{\phantom{1}i0}
		=v_i\,\chi_{,\eta}(\eta,s)\,,
		\quad
		\omega^i_{\phantom{1}j0}=0\,,\\
		&\omega^{i}_{\phantom{1}0j}
		=\omega^0_{\phantom{1}ij}
		=v_i v_j\,\chi_{,s}(\eta,s)\,,
		\quad
		\omega^i_{\phantom{1}jk}=0\,.
	\end{aligned}
\end{equation}

We next examine whether the solution \eqref{irbackground} is physically inequivalent to that found in Ref.\cite{Li:2023fto}. With the tetrads of both solutions taking the same form, $e^A{}_\mu=a(\eta)\delta^A_{\,\mu}$, the additional Lorentz transformation \eqref{lltnytg} transforms the spin connection as
\begin{equation}\label{lltnytgw}
	\widetilde{\omega}^{A}_{\phantom{1}B\mu}
	=
	\omega^{A}_{\phantom{1}B\mu}
	+
	\Lambda^{A}_{\phantom{1}M}\,
	(L^{-1})^{M}_{\phantom{1}C}
	\partial_{\mu}L^{C}_{\phantom{1}N}\,
	\left( \Lambda^{-1}\right) ^{N}_{\phantom{1}B}\,,
\end{equation}
where $L^A_{\phantom{1}B}=L^A_{\phantom{1}B}(\phi)\,$. 
Since the background scalar field depends only on conformal time, we have $\partial_iL(\phi)=0$. The spatial components of the spin connection are therefore invariant under this transformation,
\begin{equation}
	\widetilde{\omega}^{A}_{\phantom{1}Bi}
	=
	\omega^{A}_{\phantom{1}Bi}\,.
\end{equation}
With the same tetrad, the spatial components of the spin connection in our solution contain the non-separable function $\chi_{,s}(\eta,s)$, while those of Ref.\cite{Li:2023fto} have a separable spacetime dependence. Thus, the two solutions cannot be related by the additional Lorentz transformation (\ref{lltnytg}). Furthermore, the diffeomorphisms compatible with the FRW background cannot transform a separable function into a non-separable one. Hence, these two solutions cannot be related by either the additional Lorentz transformation or diffeomorphism, and are physically inequivalent.

Before proceeding to cosmological perturbations, we should show that the solution \eqref{irbackground} indeed describes an irregular universe. For the translational Killing vector fields $\xi_I^\mu=\delta^\mu_I$, with $I=1,2,3$, there exist the following non-vanishing Lie derivatives of the affine connection:
\begin{equation}
	\begin{aligned}
		\mathcal{L}_{\xi_I}\Gamma^0_{\phantom{1}0j}
		=\mathcal{L}_{\xi_I}\Gamma^j_{\phantom{1}00}
		&=v_Iv_j\chi_{,\eta s}\,,\\
		\mathcal{L}_{\xi_I}\Gamma^0_{\phantom{1}jk}
		=\mathcal{L}_{\xi_I}\Gamma^j_{\phantom{1}k0}
		&=v_Iv_jv_k\chi_{,ss}\,.
	\end{aligned}
\end{equation}
These Lie derivatives along the Killing fields $\xi_I$ are proportional to $v_I$. This means that, due to the dependence of the affine connection on the spatial vector $\vec{v}$, its translational symmetry is broken along the direction parallel to $\vec{v}$, while preserved in the plane perpendicular to $\vec{v}$.
For the rotational Killing vector fields $\xi_{I+3}^{\mu}
=\epsilon_{Ijk}\delta^\mu_jx^k$, with $I=1,2,3$, the non-vanishing Lie derivatives can only be 
\begin{equation}
	\begin{aligned}
		\mathcal{L}_{\xi_{I+3}}\Gamma^0_{\phantom{1}0j}
		=\mathcal{L}_{\xi_{I+3}}\Gamma^j_{\phantom{1}00}
		&=
		-\epsilon_{Ijk}v_k\chi_{,\eta}
		+\epsilon_{Ikl}\,v_jv_kx^l\chi_{,\eta s}\,,\\
		\mathcal{L}_{\xi_{I+3}}\Gamma^0_{\phantom{1}jk}
		=\mathcal{L}_{\xi_{I+3}}\Gamma^j_{\phantom{1}k0}
		&=
		-\epsilon_{Ikl}v_lv_{j}\chi_{,s}-\epsilon_{Ijl}v_lv_{k}\chi_{,s}
		+\epsilon_{Ilm}x^mv_lv_jv_k\chi_{,ss}\,.
	\end{aligned}
\end{equation}
One can see that these Lie derivatives vanish identically for rotations around $\vec{v}$, indicating that the full spherical symmetry is broken to the axial symmetry around $\vec{v}$.
Therefore, the affine connection is neither homogeneous nor isotropic, and the above solution~(\ref{irbackground}) describes an irregular universe. 

\section{Cosmological Perturbations around the Irregular Universe}\label{IV}

Having obtained the background solution, we now turn to the analysis of cosmological perturbations around this irregular universe. For simplicity, we neglect the contribution from other matter when calculating the quadratic action of this model, so that $S_m=0$. The perturbations of the tetrad can be parameterized as follows \cite{Li:2022mti}:
\begin{equation}\label{eperturb}
	\begin{aligned}
		&e^0_{\phantom{1}0}=a\left(1+A\right)\,,\quad e^0_{\phantom{1}i}=a\left( \partial_i\beta+\beta_i^V\right) \,,\quad e^i_{\phantom{1}0}=a\left( \partial_i\gamma+\gamma_i^V\right)\,,\\
		&e^i_{\phantom{1}j}=a\left[\left(1-\psi\right)\delta_{ij}+\partial_i\partial_j\alpha+\partial_j\alpha_i^V+\epsilon_{ijk}\left( \partial_k\lambda+\lambda_k^V\right) +\frac{1}{2}h_{ij}^T\,\right]\,,
	\end{aligned}
\end{equation} 
where the superscripts $V$ and $T$ denote vector and tensor perturbations, respectively. All vector perturbations are transverse, while the tensor perturbation $h_{ij}^T$ is transverse and traceless. The resulting metric perturbations are :
\begin{equation}
	\begin{aligned}
		&g_{00}=-a^2\left(1+2A\right)\,,\quad g_{0i}=a^2\left( \partial_iB+B_i^V\right) \,,\quad\\
		&g_{ij}=a^2\left[\left(1-2\psi\right)\delta_{ij}+2\partial_i\partial_j\alpha+\partial_{i}\alpha_{j}^V+\partial_j\alpha_i^V+h_{ij}^T\right]\,,
	\end{aligned}
\end{equation}
where $B=\gamma-\beta$ and $B_i^V=\gamma_i^V-\beta_i^V$. In addition to the tetrad perturbations, the perturbation of the scalar field can be written as
\begin{equation}\label{phiperturb}
	\phi(\eta,\vec{x})=\phi(\eta)+\delta\phi(\eta,\vec{x})\,.
\end{equation}
Owing to the local Lorentz invariance of this model, the perturbations of the spin connection can be absorbed into the tetrad perturbations through an infinitesimal Lorentz transformation, as given in Eq.\eqref{lltlambda}. The spin connection can therefore be brought back to its background form given in Eq.\eqref{irbackground}. Thus, only the tetrad perturbations need to be considered in the gravitational sector. 

In addition to local Lorentz invariance, this model is  invariant under diffeomorphisms, which provides the freedom to choose a gauge. For convenience, we adopt the unitary gauge in the following calculations : 
\begin{equation}
	\delta\phi=\alpha=0\,,
	\quad
	\alpha_i^V=0\,.
\end{equation}
We further introduce the gauge invariant variable $\zeta=\psi+\mathcal{H}\delta\phi/\phi'$, which reduces to $\zeta=\psi$ in the unitary gauge.

Since the background affine connection is neither homogeneous nor isotropic, mixing among scalar, vector, and tensor perturbations may arise. Consequently, these three sectors cannot be treated independently when studying linear perturbations in the irregular universe. In what follows, we derive the quadratic action by dealing with scalar, vector, and tensor perturbations simultaneously. By substituting the perturbations given in \eqref{eperturb} and \eqref{phiperturb} into the action \eqref{nytgaction}, we obtain
\begin{equation}\label{nytgaction(2)}
	\begin{aligned}
		S^{(2)}=&-\int d^4x a^2\left[2 \partial_i A \partial_i \zeta-\partial_i\zeta\partial_i\zeta-2\mathcal{H}\partial_i A\partial_i B+a^2 V A^2-\frac{1}{4}(\partial_iB^V_j)^2-\frac{1}{8}(h_{ij}^{T\,\prime}h_{ij}^{T\,\prime}-\partial_i h_{jk}^{T}\partial_i h_{jk}^{T})\right. \\
		&\left. +2\partial_i\partial_iB\zeta'+6\mathcal{H} A\zeta'+3\zeta^{\prime 2}+\frac{c\phi'}{2}\,\left( 4\partial_i\lambda_i\zeta-\frac{1}{4}\epsilon_{ijk} h_{il}^{T}\partial_k h_{jl}^{T}+\epsilon_{ijk}\beta_i\partial_k\beta_j-\epsilon_{ijk}\lambda_i\partial_k\lambda_j\right.\right.\\
		&\left.\left.-\epsilon_{ijk}{S_{il}}h_{jl}^{T}\beta_k+2{\hat{S}_{ij}}\beta_i\lambda_j\right)  \right]\,,
	\end{aligned}
\end{equation}
where $\beta_i=\partial_i\beta+\beta_i^V,\,\lambda_i=\partial_i\lambda+\lambda_i^V$ and
\begin{equation}
		\hat{S}_{ij}(\eta,\vec{x})=S_{ij}(\eta,\vec{x})-\delta_{ij}S_{kk}(\eta,\vec{x})\,.
\end{equation}
The presence of $S_{ij}(\eta,\vec{x})$ dependent terms in the quadratic action \eqref{nytgaction(2)} induces  apparent mixing among scalar, vector, and tensor perturbations. This mixing, however, does not necessarily imply physical mixing among the dynamical degrees of freedom, as this can only be determined after solving the constraints derived from quadratic action \eqref{nytgaction(2)}.

We now express the quadratic action \eqref{nytgaction(2)} in Fourier space to simplify the subsequent analysis. In particular, we adopt the following Fourier expansion:
\begin{equation}
	\begin{aligned}
		&S_{ij}(\eta, \vec{x})=\int \frac{d^{3}k}{(2\pi)^{\frac{3}{2}}}\, \mathcal{S}_{ij}(\eta,\vec{k})\,{e}^{\mathrm{i}\vec{k}\cdot\vec{x}}\,,\\
		&\zeta(\eta, \vec{x})=\int \frac{d^{3}k}{(2\pi)^{\frac{3}{2}}}\, \zeta(\eta,\vec{k})\,{e}^{\mathrm{i}\vec{k}\cdot\vec{x}}\,,
	\end{aligned}
\end{equation}
where the imaginary unit is denoted by $\mathrm{i}$ to distinguish it from the spatial index $i$. The same Fourier expansion is applied to $A$, $B$, $\lambda_i$, $\beta_i$ and $h_{ij}^T$. In addition, the tensor perturbation can be further expanded as
\begin{equation}
	h^{T}_{ij}(\eta,\vec{k})
	=
	\sum_{A}h_{A}(\eta,\vec{k})\,e_{ij}^{A}(\vec{k})\,,
\end{equation}
where $e_{ij}^{A}(\vec{k})$ ($A=L,R$) denotes the circular polarization bases satisfying $\epsilon_{lik}\hat{k}_{l}e_{jk}^{A}(\vec{k})
=
\mathrm{i}\,\mathfrak{p}_{A}\,e_{ij}^{A}(\vec{k}),$ with $\mathfrak{p}_{L}=-1,\,
\mathfrak{p}_{R}=1$, and $\hat{k}$ is the unit vector along $\vec{k}$. 

Due to the spatial dependence of $S_{ij}$, the terms $\epsilon_{ijk}S_{il}h_{jl}^{T}\beta_k
$ and $\hat{S}_{ij}\beta_i\lambda_j$ give rise to convolution integrals in Fourier space. Therefore, the quadratic action \eqref{nytgaction(2)} in Fourier space takes the following form:
\begin{equation}\label{nytgactionk(2)}
	\begin{aligned}
		S^{(2)}=&-\int d\eta d^3k \, a^2\left\lbrace 2 k^2 A^*  \zeta-k^2\zeta^*\zeta-2\mathcal{H}k^2 A^* B+a^2 V A^*A-\frac{1}{4}k^2B^{V^{\,*}}_i B^{V}_i-2k^2B^*\zeta'+6\mathcal{H} A^*\zeta'+3\zeta^{*\prime }\zeta^{\prime }\right. \\
		& \left.\quad-\frac{1}{4}\sum_A\left[ h_{A}^{*\prime }h_{A}^{\prime}-\omega_{A}^{2}h^*_Ah_A\right]  +\frac{c\phi'}{2}\left[  -4\mathrm{i} k_i\lambda_i^*\zeta+\mathrm{i}\epsilon_{ijk}k_i\beta_j^*\beta_k-\mathrm{i}\epsilon_{ijk}k_i\lambda_j^*\lambda_k-\beta_i^*\mathcal{Q}_i+2\lambda_i^*({\hat{\mathcal{S}}}\beta)_i\right]\right\rbrace\,,
	\end{aligned}
\end{equation}
where $\omega_{A}^{2}
=
k^{2}+c\phi'\mathfrak{p}_{A}k$ is the dispersion relation and
\begin{equation}
	\begin{aligned}
		&\mathcal{Q}_i=\int  \frac{d^3q}{(2\pi)^{\frac{3}{2}}}\,\epsilon_{ijk}\,\mathcal{S}_{jl}(\eta,\vec{k}-\vec{q})\left[ \sum_{A}h_{A}(\eta,\vec{q})\,e_{kl}^{A}(\vec{q})\right]\, ,\\
		&({\hat{\mathcal{S}}\beta})_i=\int \frac{d^3q}{(2\pi)^{\frac{3}{2}}}\,\hat{\mathcal{S}}_{il}(\eta,\vec{k}-\vec{q})\beta_{l}(\eta,\vec{q})\,.
	\end{aligned}
\end{equation}

It can be directly found out that $B_i^V$, $B$, $A$, $\lambda_i$ and $\beta_i$ are non-dynamical fields. Variation of the quadratic action (\ref{nytgactionk(2)}) with them give rise to the following constraints:
\begin{subequations}\label{constraint}
	\begin{align}
		B_i^V&=0\label{constraintbv}\,,\\
		A\mathcal{H}+\zeta'&=0\label{constraintb}\,,\\
		a^2VA-k^2\mathcal{H}B+k^2\zeta+3\mathcal{H}\zeta'&=0\label{constrainta}\,,\\
		2\mathrm{i}k_i\zeta-\mathrm{i}\epsilon_{ijk}k_j\lambda_k-({\hat{\mathcal{S}}}\beta)_i&=0\label{constraintlambda}\,,\\
		\mathrm{i}\epsilon_{ijk}k_j\beta_k+\frac{1}{2}{\mathcal{Q}}_i-({\hat{\mathcal{S}}}\lambda)_i&\label{constraintbeta}=0\,.
	\end{align}
\end{subequations}
It is straightforward to see that the first constraint \eqref{constraintbv} gives $B_i^V=0$. The constraints \eqref{constraintb} and \eqref{constrainta} can then be solved directly for $A$ and $B$, yielding
\begin{equation}\label{solutiona&b}
	A=-\frac{\zeta'}{\mathcal{H}}\,,\quad B=\frac{1}{2k^2\mathcal{H}^2}\left(2k^2\mathcal{H}\zeta+\phi^{\prime 2}\zeta'\right) \,.
\end{equation}
In contrast, the last two constraints \eqref{constraintlambda} and \eqref{constraintbeta} are more complicated due to the presence of convolution integrals, making it less straightforward to solve explicitly for $\lambda_i$ and $\beta_i$.  Nevertheless, as shown in Appendix \ref{A}, the quadratic action can eventually be reduced to the following simple form 
\begin{equation}\label{nytgactionfinal2}
	S^{(2)}=\int d\eta d^{3}k\,\left[ 
	\frac{z^{2}}{2}\left(|\zeta'|^{2}-k^{2}|\zeta|^{2}\right)
	+\frac{a^{2}}{4}\sum_{A}\left(|h_{A}'|^{2}-\omega_{A}^{2}|h_{A}|^{2}\right)
	-\frac{ca^{2}\phi'k}{\sqrt{2}}\zeta^{*}\left( \sum_{A}\mathfrak{p}_A h_{A}\right) \right] \,,
\end{equation}
where $z^{2}=a^{2}\phi'^{2}/\mathcal{H}^{2}$. From the quadratic action \eqref{nytgactionfinal2}, it can be seen that there are one scalar and two tensor dynamical degrees of freedom. Moreover, the helicity dependent dispersion relation $\omega_A^2$ leads to the velocity birefringence phenomenon of GWs. It is also worth noting that the coefficients of the perturbations are neither dependent on $\vec{v}$ nor $\vec{x}$. Therefore, although the background solution depends explicitly on the spatial coordinates $\vec{x}$ and the constant vector \(\vec{v}\), the resulting evolution equations for the scalar and tensor perturbations remain homogeneous and isotropic.

The last term in the action \eqref{nytgactionfinal2} exhibits direct mixing between scalar and tensor perturbations. This mixing implies that the scalar and tensor sectors are no longer dynamically independent at linear perturbation level and can influence each other's evolution. The corresponding equations of motion obtained by varying the action with respect to the scalar and tensor perturbations are:
\begin{equation}\label{eomcouple}
	\begin{aligned}
		&\zeta''+2\frac{z'}{z}\zeta'+k^{2}\zeta+\frac{ca^{2}\phi'k}{\sqrt{2}z^{2}}\left(h_R-h_L\right) =0\,,\\
		&h_{L}''+2\mathcal{H}h_{L}'+\omega_{L}^{2}h_{L}-\sqrt{2}c\phi' k\zeta=0\,,\\
		&h_{R}''+2\mathcal{H}h_{R}'+\omega_{R}^{2}h_{R}+\sqrt{2}c\phi' k\zeta=0\,.
	\end{aligned}
\end{equation}

These equations show that the scalar perturbation acts as a helicity-dependent source for the tensor perturbations, thus affecting the left- and right-handed polarization modes differently. The resulting difference between these two circular polarization modes, in turn, modifies the evolution of the scalar perturbation through the combination $h_R-h_L$. Given the frequency $\omega_A=k\sqrt{1+c\phi'\mathfrak{p}_A/k}$, the condition $|c\phi'/k|>1$ leads to $\omega_A^2<0$, so that one of the circular polarization modes undergoes a tachyonic instability. In particular, for $c>0$ and $\phi'<0$, the right-handed polarization mode can be exponentially enhanced by this instability. Furthermore, through the mixing between scalar and tensor perturbations, this enhancement can in turn influence the evolution of the scalar perturbation and the left-handed polarization mode. When applied to inflation, this mechanism can give rise to interesting phenomenological consequences, as we will explore in the next section.

\section{Inflation in the Irregular Universe}\label{V}

We now assume that the axion-like field $\phi$ acts as the inflaton and investigate the resulting phenomenology in the irregular universe. Unlike standard inflationary models, where scalar and tensor perturbations decouple at the linear level, our framework induces mixing between the two sectors so that the tachyonic instability of a single tensor polarization mode can affect both scalar perturbation and the other polarization mode. It is therefore of particular interest to realize an inflationary regime in which this instability is triggered and examine how the resulting growth of the unstable mode influences the coupled evolution of scalar and tensor perturbations.
For this purpose, we consider a toy model in which the scalar field $\phi$ evolves in a Starobinsky-like potential with a step feature~\cite{Kefala:2020xsx,Stamou:2024lqf}, of the form: 
\begin{equation}\label{potential}
	V(\phi)=M^2\left( 1-e^{-\alpha\phi}\right)^2\Big[ 1+F\left( \phi\right) \Big]\, ,
\end{equation}
where
\begin{equation}
	F(\phi)={\mathcal A}\left[ 1+\tanh\left(\frac{\phi-\phi_0}{\sigma}\right) \right]\,,
\end{equation}
with $\mathcal{A}$, $\phi_0$, and $\sigma$ characterizing the amplitude, location, and width of the step, respectively. The original Starobinsky potential \cite{Starobinsky:1980te} is recovered when ${\mathcal A}=0$ and $\alpha=\sqrt{2/3}$. The function $F(\phi)$ introduces a step-like feature, which, for suitable parameter choices, allows the inflaton to slowly roll down the potential initially in a region away from $\phi_0$, accelerate as it approaches $\phi_0$, and subsequently decelerate after passing through the step. Such step-like potentials have been used to enhance the primordial scalar power spectrum at small scales, leading to PBH formation~\cite{Kefala:2020xsx,Stamou:2024lqf}. A similar structure in the potential has been adopted in the NYTG model to amplify the difference between the left- and right-handed polarization modes of tensor perturbations, thereby generating chiral primordial GWs during inflation~\cite{Cai:2021uup}.
In the following numerical calculations, we choose the parameters ${\mathcal A}=5\times10^4$, $\phi_0=20.2$, $\sigma=1.74$ and $\alpha=4.3\times10^{-2}$. The number of e-folds remaining until the end of inflation is defined as $N=\ln(a_{\mathrm{end}}/a)$, with $a_{\mathrm{end}}$ denoting the scale factor at the end of inflation. Accordingly, the pivot scale $k_{\mathrm{CMB}}=0.05\, \mathrm{Mpc}^{-1}$ is taken to exit the Hubble horizon at $N=60$. 

\begin{figure}[htbp]
	\centering
	\captionsetup{justification=raggedright}
	\includegraphics[scale=0.523]{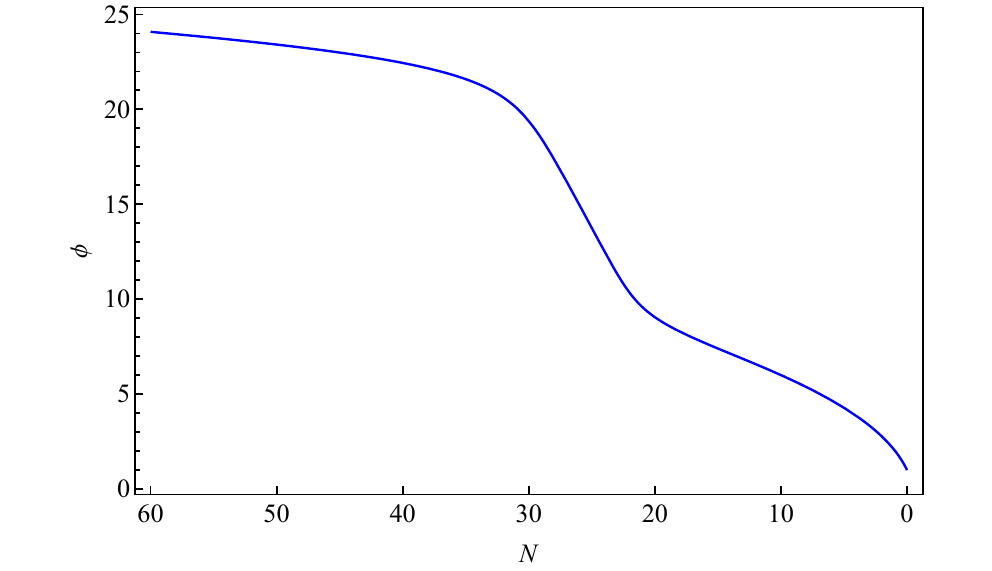}
	\includegraphics[scale=0.533]{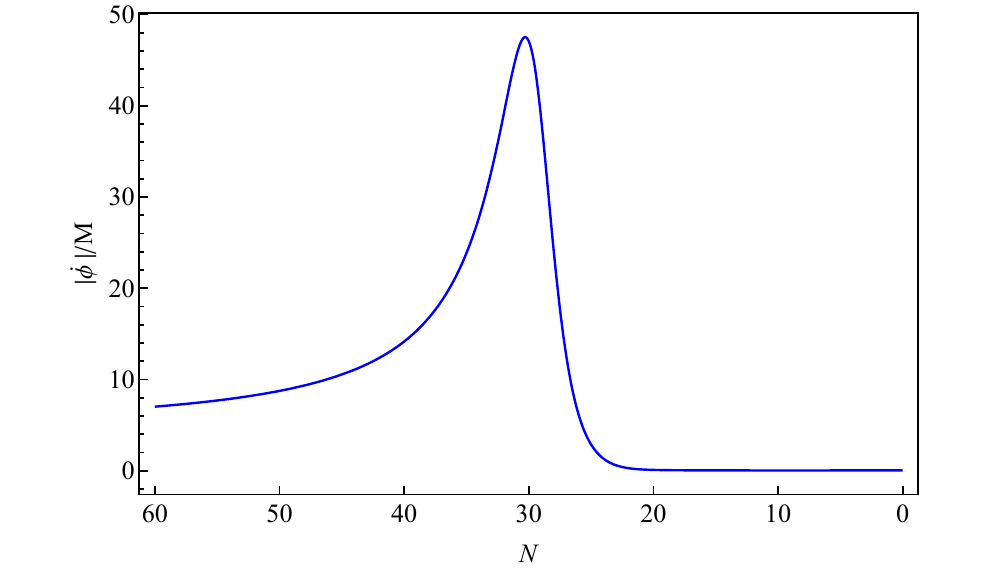}
	\caption{\small Left panel: The evolution of $\phi$ as a function of $N$. Right panel: The evolution of $|\dot{\phi}|/M$ as a function of $N$.}
	\label{phi}
\end{figure}

The corresponding background equations can be written as:
\begin{equation}
	3 H^2 =\frac{\dot{\phi}^{\, 2}}{2}+V(\phi)\,,\quad -2\dot{H}-3H^2=\frac{\dot{\phi}^{\, 2}}{2}-V(\phi) \, ,\quad\ddot{\phi}+3H \dot{\phi}+V_{,\phi}=0\,,
\end{equation}
where the dot denotes a derivative with respect to physical time $t$ and $H=\dot{a}/a$.
Numerically solving the background equations given above, we obtain the evolution of $\phi$ and $|\dot{\phi}|/M$ as functions of $N$, as shown in Fig.\ref{phi}. The results show that, as inflation proceeds, the magnitude of the inflaton velocity increases as $\phi$ approaches $\phi_0$, then  reaches its maximum around $N\simeq30$, and subsequently decreases after the inflaton passes through the step.  Eventually, inflation ends when the inflaton reaches $\phi_{\mathrm{end}}\simeq0.97$, after which it is assumed to decay into radiation immediately.

Having determined the background evolution, we now numerically solve the perturbation equations \eqref{eomcouple} and analyze the resulting primordial power spectra, along with other relevant physical quantities. We choose the coupling parameter $c$ to be $c=3.543$, while the parameter $M$ in the potential \eqref{potential} is fixed by requiring the scalar power spectrum at the pivot scale to match the amplitude, $\mathcal{P}_\zeta(k_{CMB})\simeq2.1\times10^{-9}$ \cite{Planck:2018jri}, yielding $M\simeq8.59\times10^{-10}$. For each Fourier mode, we set the initial time for the numerical evolution at $k/\mathcal{H}=500$, where the mode is well inside the Hubble horizon and the Bunch-Davies initial conditions provide a good approximation for scalar and tensor perturbations.
Due to the mixing between scalar and tensor perturbations, each perturbation generally receives contributions from all three independent initial modes. Therefore, all of these contributions must be taken into account when calculating the power spectra. 
For instance, after canonical quantization, the left-handed polarization mode of tensor perturbations can be expanded as
\begin{equation}
	{h}_L=\sum_{I=s,l,r}\left[\, h_{L,k}^{(I)}\hat{a}^{(I)}_{\vec{k}}+h_{L,k}^{(I)*}\hat{a}^{(I)\dagger}_{\vec{-k}}\,\right] \,,
\end{equation}
where the superscripts $s$, $l$, and $r$ label the contributions to the left-handed polarization mode arising from the independent initial scalar, left-handed, and right-handed polarization modes, respectively. 
The corresponding left-handed tensor power spectrum is given by
\begin{equation}
	\mathcal{P}_L=\mathcal{P}_L^{(l)}+\mathcal{P}_L^{(r)}+\mathcal{P}_L^{(s)}\, .
\end{equation}

\begin{figure}[htbp]
	\centering
	\captionsetup{justification=raggedright}
	\includegraphics[scale=0.47]{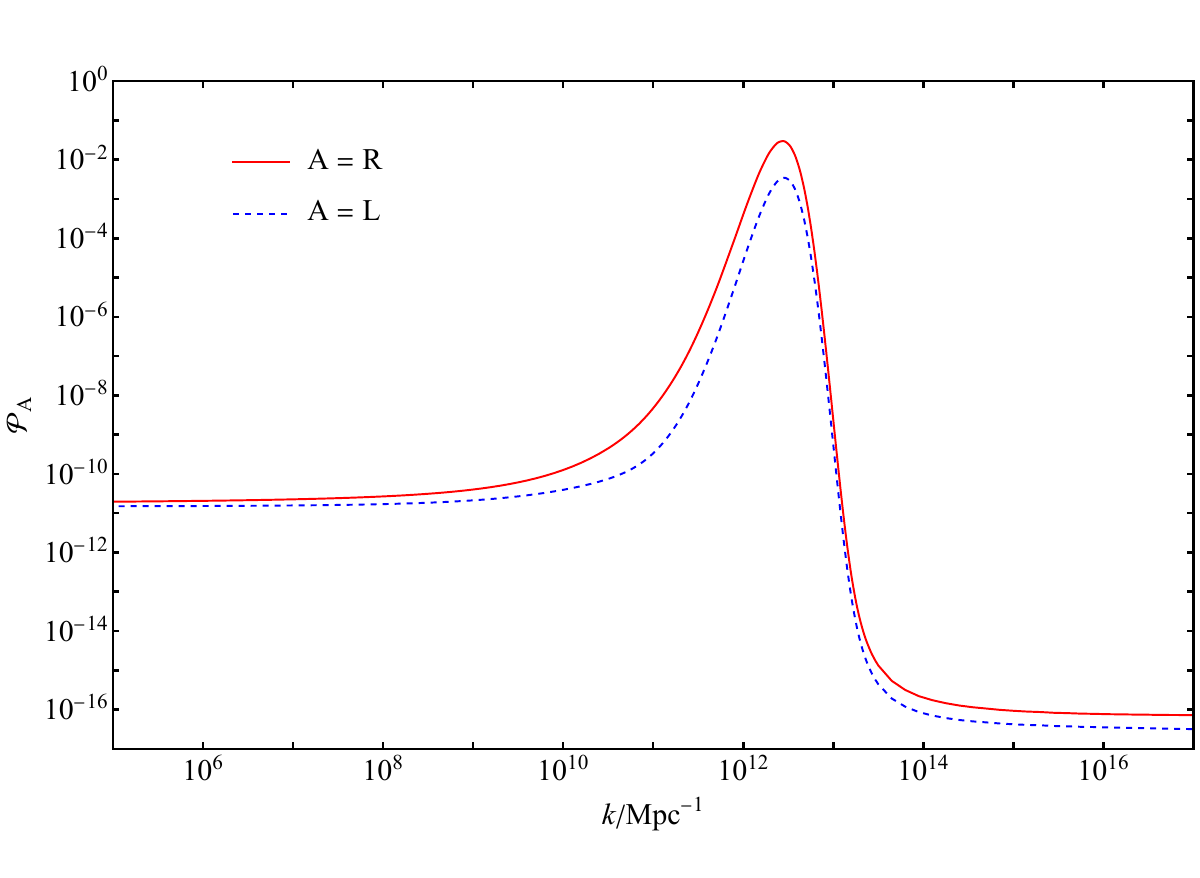}
	\caption{\small The right- and left-handed primordial tensor power spectra \(\mathcal{P}_A(k)\) in the irregular universe.}
	\label{ptensor}
\end{figure}

The resulting tensor power spectra, $\mathcal{P}_A=k^3\langle h_A^\dagger h_A\rangle/\pi^2$, 
are shown in Fig.\ref{ptensor}. During inflation, the right-handed polarization mode of tensor perturbations experiences a tachyonic instability, leading to a rapid growth in its amplitude. Since the scalar and tensor sectors are mixed, this enhancement is subsequently transferred to the scalar perturbation and then to the left-handed polarization mode. As a result, both the left- and right-handed tensor power spectra exhibit significant peaks around $k\simeq2.8\times10^{12}\,\mathrm{ Mpc^{-1}}$. However, since the right-handed polarization mode is directly enhanced by the tachyonic instability, while the left-handed polarization mode is subsequently enhanced through the mixing term, the numerical results show that the right-handed tensor power spectrum remains larger than the left-handed one.

\begin{figure}[H]
	\centering
	\captionsetup{justification=raggedright}
	\includegraphics[scale=0.432]{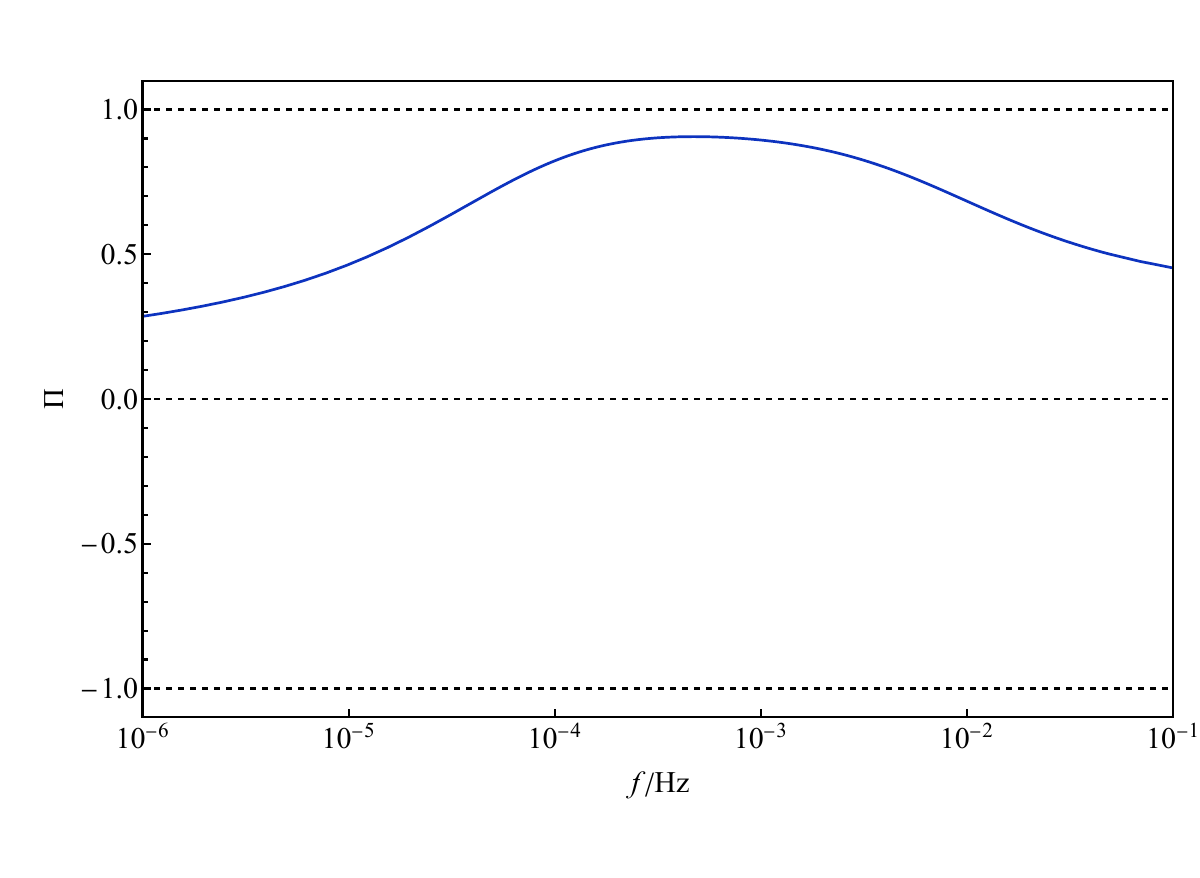}
	\includegraphics[scale=0.433]{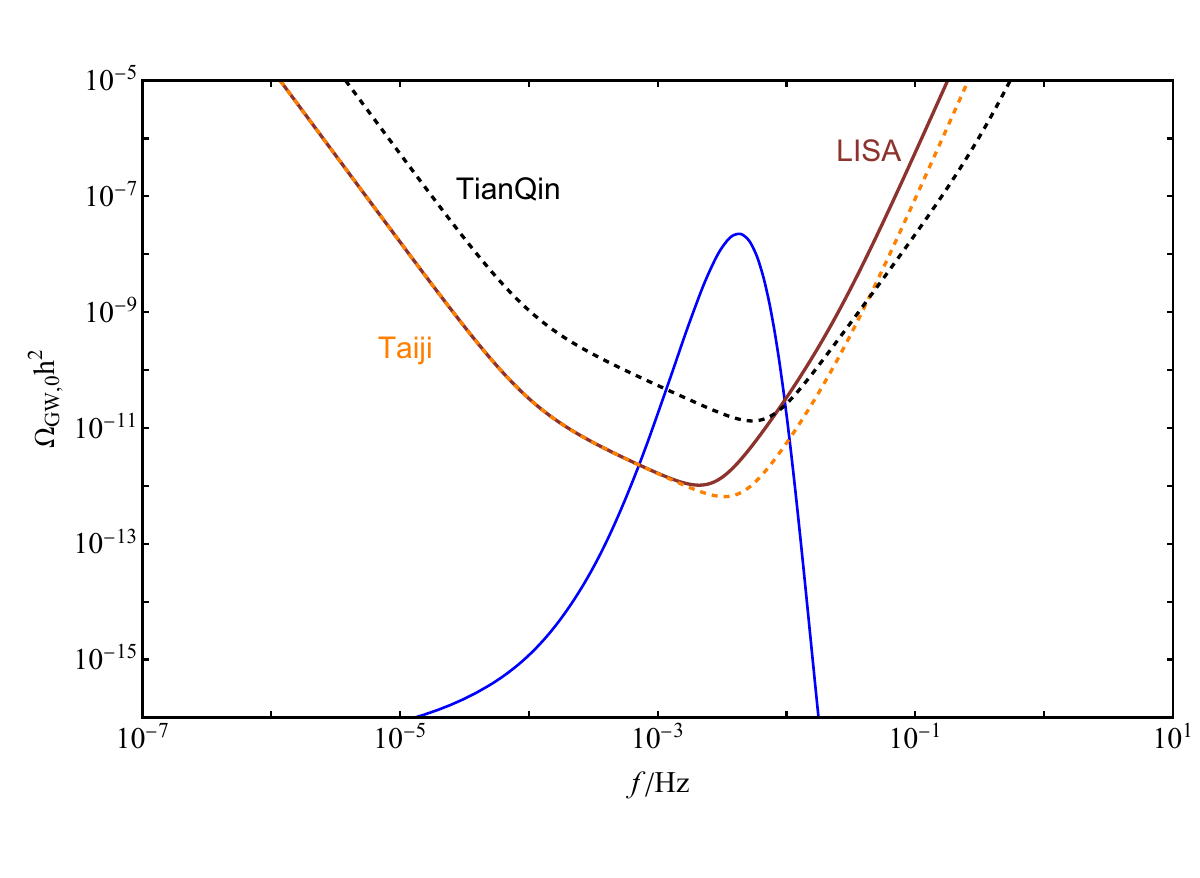}
	\caption{\small Left panel:  The degree of the circular polarization $\Pi$ as a function of frequency $f$. Right panel: The present-day energy spectrum $\Omega_{\mathrm{GW,0}}h^2$ of the predicted GW background as a function of frequency $f$. The brown solid line, orange, and black dashed lines represent the sensitivity curves of LISA \cite{LISA:2017pwj}, Taiji \cite{Ruan:2018tsw}, and TianQin \cite{TianQin:2015yph}, respectively.}
	\label{omegapi}
\end{figure}

To further quantify the relative difference between the left- and right-handed tensor power spectra, we introduce the degree of the circular polarization, defined as
\begin{equation}
	\Pi=\frac{\mathcal{P}_R-\mathcal{P}_L}{\mathcal{P}_R+\mathcal{P}_L}\,.
\end{equation}
From this definition, $\Pi=1$ and $\Pi=-1$ correspond to fully right-handed and fully left-handed polarized GWs, respectively. In our numerical results, $\Pi$ reaches a maximum value of approximately $\Pi\simeq0.91$ in the frequency range from $10^{-4}\,\mathrm{Hz}$ to $10^{-3}\,\mathrm{Hz}$, indicating that the resulting GW signal is strongly right-handed polarized. The degree of the circular polarization $\Pi$ as a function of frequency is shown in the left panel of Fig.\ref{omegapi}.

In addition to the degree of the circular polarization, the current energy spectrum of GWs arising from linear tensor perturbations is shown in the right panel of Fig.\ref{omegapi}. Its relation to the tensor power spectrum generated during inflation is given by~\cite{Cai:2021uup,Inomata:2021zel}
\begin{equation}
	\Omega_{\mathrm{GW,0}}h^2=6.8\times10^{-7}\left(  \mathcal{P}_R+\mathcal{P}_L\right) \,.
\end{equation}
It can be seen that the predicted energy spectrum of the stochastic GW background lies well above the sensitivity curves of LISA \cite{LISA:2017pwj}, Taiji \cite{Ruan:2018tsw} and TianQin \cite{TianQin:2015yph} in the mHz frequency range. More importantly, the GW signal exhibits a sizable chirality in the same frequency range, with $\Pi\simeq0.8$ near the peak of the GW energy spectrum. The corresponding quantity  $\Pi\,\Omega_{\mathrm{GW},0}h^2$  reaches $\mathcal{O}(10^{-8})$, several orders of magnitude above the reference sensitivity of order $10^{-12}$ estimated for the LISA-Taiji network in the mHz frequency range \cite{Orlando:2020oko,Seto:2020zxw}. These results suggest that the chirality of the GW signal predicted by this model can be potentially detected by the LISA-Taiji network.

\begin{figure}[H]
	\centering
	\captionsetup{justification=raggedright}
	\includegraphics[scale=0.432]{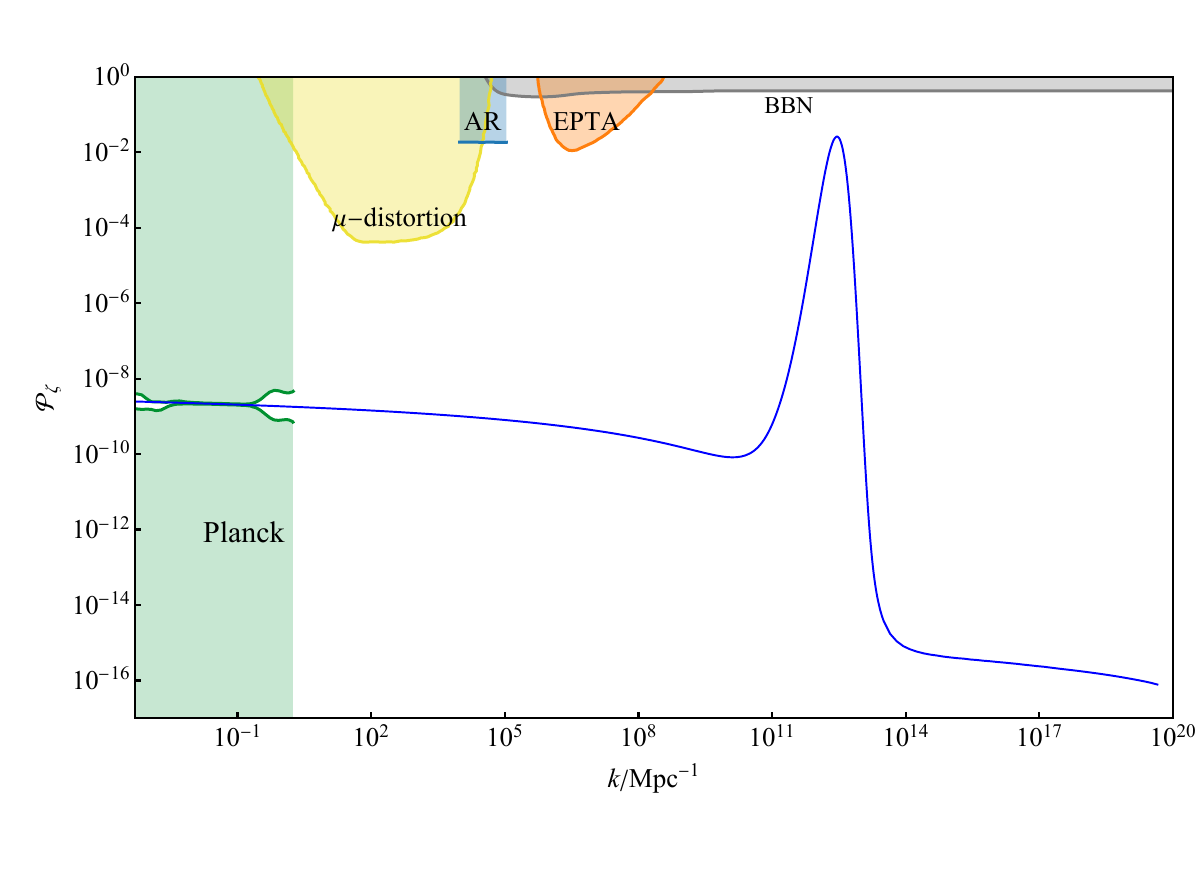}
	\includegraphics[scale=0.433]{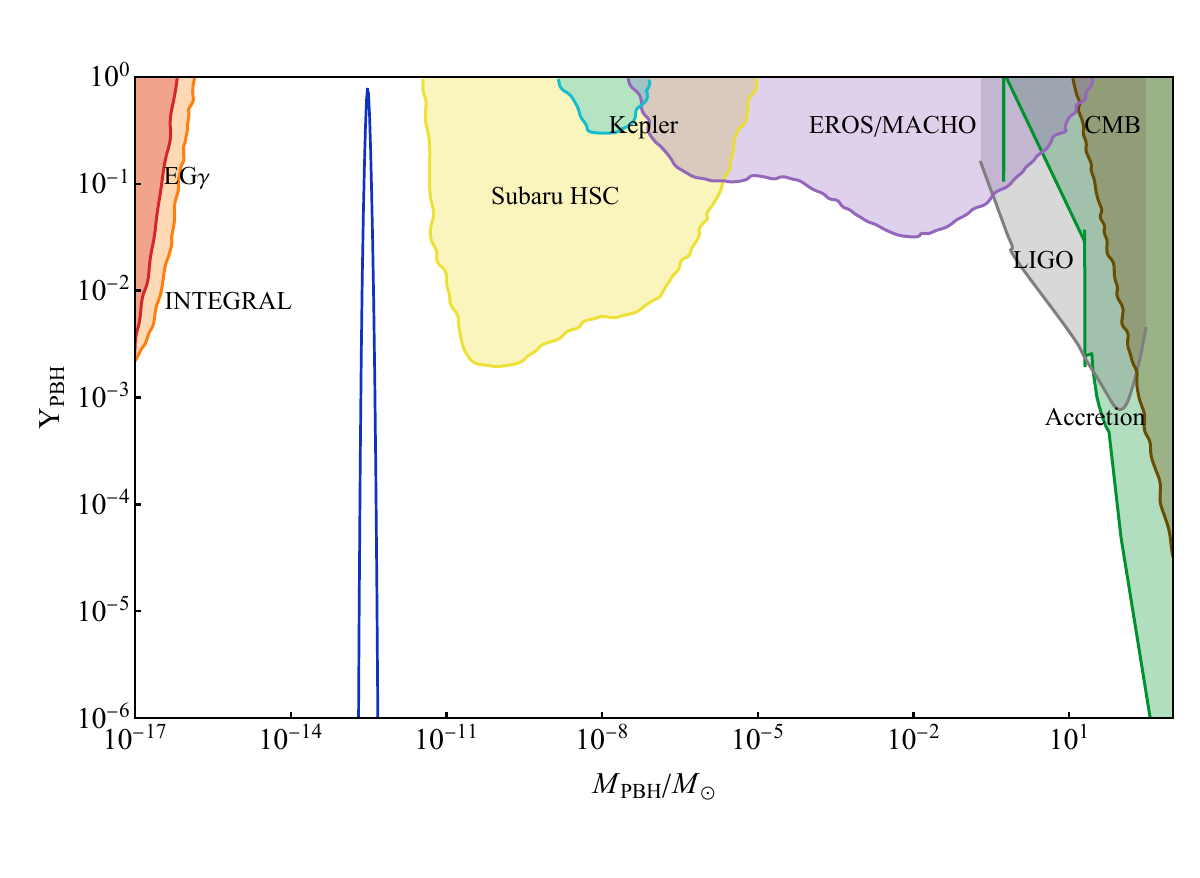}
	\caption{\small Left panel: The primordial scalar power spectrum is shown by the blue curve. The green shaded region represents the constraint from CMB observations~\cite{Planck:2018jri}, while the yellow, blue, orange, and gray regions correspond to constraints from $\mu$-distortion of CMB~\cite{Fixsen:1996nj,Chluba:2012we}, acoustic reheating (AR)~\cite{Inomata:2016uip,Jeong:2014gna}, PTA observations~\cite{Inomata:2018epa} and Big Bang nucleosynthesis (BBN)~\cite{Inomata:2018epa}, respectively. Right panel: The blue curve shows the predicted PBH abundance. The shaded regions indicate extragalactic gamma-ray constraints from PBH evaporation (EG$\gamma$, red)~\cite{Carr:2009jm}; constraints from the galactic center 511~keV gamma-ray line (INTEGRAL, orange)~\cite{Laha:2019ssq,Dasgupta:2019cae,Laha:2020ivk}; microlensing constraints from Subaru HSC (yellow)~\cite{Niikura:2017zjd}, the Kepler satellite (cyan)~\cite{Griest:2013esa}, and EROS/MACHO (purple)~\cite{EROS-2:2006ryy}; accretion constraints from CMB observations (brown)~\cite{Ali-Haimoud:2016mbv,Poulin:2017bwe} and complementary accretion constraints (green)~\cite{Carr:2020gox}; and constraints on the PBH binary merger rate inferred from LIGO/Virgo observations (gray)~\cite{Vaskonen:2019jpv}.}
	\label{pspbh}
\end{figure}

Through the mixing between scalar and tensor perturbations, the amplified circular polarization modes can also lead to an enhancement of the scalar perturbation. The resulting scalar power spectrum, $\mathcal{P}_{\zeta}=k^3\left\langle \zeta^\dagger\zeta \right\rangle/(2\pi^2)$, is shown in the left panel of Fig.\ref{pspbh}, where the shaded regions represent various observational constraints on the scalar power spectrum over a wide range of scales. At the pivot scale $k_{\mathrm{CMB}}=0.05\, \mathrm{Mpc}^{-1}$, the scalar spectral index $n_s$ and tensor-to-scalar ratio $r$ are found to be $n_s\simeq0.96$ and $r\simeq0.016$, respectively. The scalar power spectrum exhibits a significant peak around $k\simeq2.88\times10^{12}\,\mathrm{Mpc}^{-1}$, with an  amplitude of $\mathcal{P}_{\zeta}^{\mathrm{peak}}\simeq2.60\times10^{-2}$. 
Such an enhancement of the primordial scalar power spectrum on small scales can lead to the formation of PBHs. Unlike astrophysical black holes originating from stellar evolution, PBHs can form in the early universe through the gravitational collapse of large primordial density perturbations~\cite{Carr:1974nx,Hawking:1971ei}. In particular, overdense regions with density contrasts exceeding a critical threshold can undergo gravitational collapse when the scalar perturbations reenter the horizon during the radiation dominated epoch, producing PBHs with masses closely related to the horizon mass at formation~\cite{Carr:2016drx,Sasaki:2018dmp}. Generating such small scale enhancements during inflation has been extensively studied~\cite{Yi:2020cut,Yang:2024ntt,Pi:2022zxs}, as PBHs may account for a significant fraction, or even all, of dark matter in certain mass windows and offer a unique probe of primordial fluctuations on scales much smaller than those constrained by CMB observations.

Motivated by these considerations, we now evaluate the PBH abundance resulting from the enhanced scalar power spectrum in our model. The abundance of PBHs, denoted by $Y_{\mathrm {PBH}}$, is defined as the ratio of the PBH energy density at present to that of the dark matter and can be expressed as \cite{Yi:2020cut,Yang:2024ntt}
\begin{equation}
	Y_{\mathrm {PBH}}=\frac{\beta_{\mathrm{PBH}}}{3.94\times10^{-9}}
	\left(\frac{\gamma}{0.2}\right)^{1/2}
	\left(\frac{g_*}{10.75}\right)^{-1/4}
	\left(\frac{0.12}{\Omega_{ \mathrm{DM,0}}h^2}\right)
	\left(\frac{M_{\mathrm{PBH}}}{M_\odot}\right)^{-1/2}\,.
\end{equation}
Here, the parameter $\gamma$ is taken to be $\gamma=0.2$ \cite{Carr:1975qj}, $g_*$ denotes the effective degrees of freedom at the time of PBH formation, and $\Omega_{ DM,0}$ is the energy density parameter of dark matter at present, with $\Omega_{ \mathrm{DM,0}}h^2=0.12$. The quantity $M_\odot$ represents the solar mass, while $M_{\mathrm{PBH}}$ denotes the PBH mass, which is given by
\begin{equation}
	M_{\mathrm{PBH}}=3.68
	\left(\frac{\gamma}{0.2}\right)
	\left(\frac{g_*}{10.75}\right)^{-1/6}
	\left(\frac{k}{10^6\,{\rm Mpc}^{-1}}\right)^{-2}
	M_\odot\,.
\end{equation}
Furthermore, $\beta_{\mathrm{PBH}}$ denotes the PBH energy density fraction at formation. Adopting the widely used Press-Schechter formalism~\cite{Press:1973iz}, one can relate it to the scalar power spectrum as~\cite{Yi:2020cut,Yang:2024ntt}
\begin{equation}
	\beta_{\mathrm{PBH}}=\frac{\rho_{\mathrm{PBH}}}{\rho_{\rm tot}}
	\simeq\sqrt{\frac{2}{\pi}}
	\frac{\sqrt{\mathcal{P}_\zeta}}{\mu_c}
	\exp\left(-\frac{\mu_c^2}{2\mathcal{P}_\zeta}\right)\,,
\end{equation}
where $\mu_c=9\delta_c/(2\sqrt{2})$, with $\delta_c$ denoting the threshold of the density contrast for PBH formation, usually taken to be $\delta_c=0.4$ \cite{Harada:2013epa,Yi:2020cut}. 
The results are presented in the right panel of Fig.~\ref{pspbh}, where the shaded regions represent various observational constraints on the PBH abundance over a wide range of masses. For relatively light PBHs, Hawking evaporation leads to gamma-ray constraints from the extragalactic background~\cite{Carr:2009jm} and INTEGRAL observations~\cite{Laha:2019ssq,Dasgupta:2019cae,Laha:2020ivk}. Gravitational microlensing observations, such as those from Subaru HSC~\cite{Niikura:2017zjd}, Kepler~\cite{Griest:2013esa}, and EROS/MACHO~\cite{EROS-2:2006ryy}, constrain the abundance of PBHs over an intermediate mass range of roughly $10^{-11}\,M_\odot$ to $10\,M_\odot$. For more massive PBHs, additional constraints arise from matter accretion, which can affect the thermal and ionization history of the universe~\cite{Ali-Haimoud:2016mbv,Poulin:2017bwe,Carr:2020gox}, and from the merger rate of PBH binaries inferred from LIGO/Virgo observations~\cite{Vaskonen:2019jpv}. In our model, the enhanced scalar power spectrum gives rise to PBHs with masses of order $10^{-13}M_\odot$, and the resulting PBH abundance peaks at $M_{\mathrm{PBH}}\simeq 3\times 10^{-13}\,M_\odot$, which lies within an unconstrained mass window. The peak abundance reaches $Y_{\mathrm{PBH}}\simeq0.77$, suggesting that PBHs can constitute a substantial fraction of dark matter in this model.
\\

\section{Conclusion}\label{VI}

Most cosmological applications of NYTG model were based on a strong assumption about the background solution of the universe: both the metric and the affine connection are homogeneous and isotropic. However, within the NYTG model, the irregular universe, in which the high symmetry requirement on the affine connection is relaxed, has so far been investigated only in Ref.\cite{Li:2023fto}. In this paper, we revisited the problem of irregular universe in the NYTG model and found a branch of irregular universe solutions that generalizes the one obtained in Ref.\cite{Li:2023fto}. Within this branch, we focused on a specific new solution that is physically inequivalent to the previous one. A subsequent analysis of cosmological perturbations around this irregular universe background presents a mixing between the scalar and tensor perturbations at the linear level. This peculiar feature may be attributed to the fact that the affine connection is neither homogeneous nor isotropic. Applying this irregular universe to the inflation model with a step-like feature in the potential, we showed that the right-handed polarization mode of tensor perturbations undergo amplification due to the tachyonic instability. This enhancement is subsequently transferred to the scalar perturbation and then to the left-handed polarization mode through the scalar-tensor mixing. Both scalar and tensor power spectra are therefore significantly enhanced at small scales. As a consequence, the enhanced tensor power spectra results in a strongly chiral stochastic GW signal that can be detected by the LISA-Taiji network. Meanwhile, the enhanced scalar perturbation leads to a substantial PBH abundance that can account for a significant fraction of dark matter in the universe. These results highlight the rich phenomenology and potential observational signatures of the irregular universe in the NYTG model.
\\

\textbf{Acknowledgments:} This work is supported by NSFC under Grant No. 12575067, 12247103 and 12075231. We thank Prof. Shi Pi for the helpful discussions.

\appendix

\section{Solutions of the constraints}\label{A}

We now turn to eliminating $\lambda_i$ and $\beta_i$ from the quadratic action \eqref{nytgactionk(2)} using the constraint equations \eqref{constraintlambda} and~\eqref{constraintbeta}. Since $\vec{v}$ is a constant spatial vector, we choose the $z$-axis to be parallel with $\vec{v}$, such that $\vec{v}=(0,0,v)$, with $v=\sqrt{\delta_{ij}v^iv^j}$. Denoting the angle between $\vec{k}$ and $\vec{v}$ by $\theta$, we can, without loss of generality, choose $\vec{k}$ to be
\begin{equation}
	\vec{k}=(k_1,k_2,k_3)=(k\sin\theta,0,k\cos\theta)\,.
\end{equation}
With this choice of coordinates, we obtain 
\begin{equation}
	\mathcal{S}_{ij}(\eta,\vec{k})=v^2\widetilde{\chi}_{,s}\, \left(\begin{array}{ccc}0&0&0\\0&0&0\\0&0&1\end{array}\right)\,,\quad\hat{\mathcal{S}}_{ij}(\eta,\vec{k})=-v^2\widetilde{\chi}_{,s}\,\left(\begin{array}{ccc}1&0&0\\0&1&0\\0&0&0\end{array}\right)\,,
\end{equation}
where the non-vanishing function  $\widetilde{\chi}_{,s}(\eta,\vec{k})$ represents for the Fourier transform of $\chi_{,s}(\eta,\vec{x})$. Consequently, the quantities $\mathcal{Q}_i$, $(\hat{\mathcal{S}}\lambda)_i$ and $(\hat{\mathcal{S}}\beta)_i$ take the forms
\begin{equation}
	\mathcal{Q}_i=\left( -v^2\left(Xh\right)_{23},v^2\left(Xh\right)_{13},0\right) \,,\quad (\hat{\mathcal{S}}y)_i=\left(-v^2\left(Xy\right)_1,-v^2\left(Xy\right)_2,0 \right)\,,
\end{equation}
where $y_i$ denotes either $\lambda_i$ or $\beta_i$, and
\begin{equation}
	\begin{aligned}
		\left( Xh\right)_{ij} &=\int \frac{d^3q}{(2\pi)^{3/2}}\widetilde{\chi}_{,s}(\eta,\vec{k}-\vec{q})h_{ij}^{T}(\eta,\vec{q})\,,\\
		\left( Xy\right)_i &=\int \frac{d^3q}{(2\pi)^{3/2}}\widetilde{\chi}_{,s}(\eta,\vec{k}-\vec{q})y_{i}(\eta,\vec{q})\,.
	\end{aligned}
\end{equation}
The constraint equations \eqref{constraintlambda} and \eqref{constraintbeta} then reduce to the following six  equations:
\begin{subequations}
	\begin{align}
		2\mathrm{i}k_1\zeta+\mathrm{i}k_3\lambda_2+v^2\left( {X}\beta\right)_1 &=0\,,\\
		-\mathrm{i}k_3\lambda_1+\mathrm{i}k_1\lambda_3+v^2\left( X\beta\right)_2 &=0\,,\\
		2\mathrm{i}k_3\zeta-\mathrm{i}k_1\lambda_2&=0\,,\\
		\mathrm{i}k_3\beta_2+\frac{1}{2}v^2\left(X h\right)_{23} -v^2\left(X\lambda\right)_1&=0\,,\\
		-\mathrm{i}k_1\beta_3+\mathrm{i}k_3\beta_1+\frac{1}{2}v^2\left(X h\right)_{13}+v^2\left(X\lambda\right)_2&=0\,,\\
		\mathrm{i}k_1\beta_2&=0\,.
	\end{align}
\end{subequations}
The above constraint equations will lead to the solution for $\lambda_i$
\begin{equation}
	\lambda_i=\left(\frac{h_{23}^{T}}{2}\,,\frac{2k_3}{k_1}\zeta\,,\frac{k_3}{2k_1}h_{23}^{T}\right)\,.
\end{equation}
As for $\beta_i$, we obtain
\begin{equation}
		(X\beta)_1=-\frac{2\mathrm{i}k^2}{k_1v^2}\zeta\,,\quad \beta_2=0\,,\quad
		\beta_3=\frac{k_3}{k_1}\beta_1+\frac{v^2}{2\mathrm{i}k_1}\left[(Xh)_{13}+2(X\lambda)_2\right]\,.
\end{equation}
Since $\lambda_i$ and $\beta_i$ do not mix with the other non-dynamical fields in the quadratic action \eqref{nytgactionk(2)}, we can consider the terms involving these two fields separately and then substitute the above solutions into this part of the action. This gives
\begin{equation}\label{nytgactionbl}
	\begin{aligned}
		S^{(2)}_{\beta\lambda}&=-\int d\eta d^3k \, \frac{a^2
		c\phi'}{2}\left\lbrace   -2\mathrm{i} k_i\lambda_i^*\zeta-\lambda_i^*\left[2\mathrm{i} k_i\zeta-\mathrm{i}\epsilon_{ijk}k_j\lambda_k-({\hat{\mathcal{S}}}\beta)_i\right] -\beta_i^* \left[ \mathrm{i}\epsilon_{ijk}k_j\beta_k+\frac{1}{2}\mathcal{Q}_i-({\hat{\mathcal{S}}}\lambda)_i\right] -\frac{1}{2}\beta_i^*\mathcal{Q}_i\right\rbrace\\
		&= -\int d\eta d^3k \, \frac{a^2
		c\phi'}{2} \left[ -2\mathrm{i} k_1\lambda_1^*\zeta -2\mathrm{i} k_3\lambda_3^*\zeta +\frac{v^2}{2}h_{23}^{T*}\left(X\beta\right)_1\right] \\
		&=\int d\eta d^3k \,\frac{ \mathrm{i} a^2 c\phi'k^2}{k_1}h_{23}^{T*}\zeta\,.
	\end{aligned}
\end{equation}
In the above derivation, these identities have been used:
\begin{equation}
	\int d\eta d^3k\,\lambda_i^*({\hat{\mathcal{S}}}\beta)_i=\int d\eta d^3k\,\beta_i^*({\hat{\mathcal{S}}}\lambda)_i\,,\quad \int d\eta d^3k\,\beta_1^*(Xh)_{23}=\int d\eta d^3k\,h_{23}^{T*}\left(X\beta\right)_1\,.
\end{equation}
For the wave vector $\vec{k}$ specified above, the linear polarization bases can be constructed by rotating the standard polarization bases for propagation along the $z$-axis through an angle $\theta$ about the $y$-axis
\begin{equation}
	e^+_{ij}=\mathbf{R}_\theta \left(\begin{array}{ccc}1&0&0\\0&-1&0\\0&0&0\end{array}\right)\mathbf{R}_\theta^T\,,\quad e^\times_{ij}=\mathbf{R}_\theta \left(\begin{array}{ccc}0&1&0\\1&0&0\\0&0&0\end{array}\right)\mathbf{R}_\theta^T\,,\quad \mathbf{R}_\theta=\left(\begin{array}{ccc}\mathrm{cos}\theta&0&\mathrm{sin}\theta\\0&1&0\\-\mathrm{sin}\theta&0&\mathrm{cos}\theta\end{array}\right)\,.
\end{equation}
The corresponding circular polarization bases are then defined by $e^A_{ij}=\frac{1}{\sqrt{2}}\left(e^+_{ij}+\mathrm{i}\mathfrak{p}_Ae^\times_{ij}\right) $, from which one directly obtain $e^A_{23}=-\mathrm{i}\mathfrak{p}_A\mathrm{sin}\theta/\sqrt{2}$. The quadratic action \eqref{nytgactionbl} then reduces to
\begin{equation}\label{lb2}
	S^{(2)}_{\beta\lambda}=-\int d\eta d^3k \,\frac{c\,a^2\phi'k}{\sqrt{2}}\,\zeta^*\left( \sum_{A}\mathfrak{p}_A h_A\right)\,.
\end{equation}
Combining \eqref{lb2} with the result obtained by substituting the solutions for \(B_i^V\), \(B\), and \(A\) into the remaining terms of the quadratic action \eqref{nytgactionk(2)}, we finally obtain the reduced quadratic action \eqref{nytgactionfinal2}. Furthermore, even when $\chi_{,s}(\eta,\vec{x})$ takes the separable form in Ref.~\cite{Li:2023fto} without further assuming $F(s)=s$, one can still follow the procedure above to obtain the same quadratic action \eqref{nytgactionfinal2}.

\bibliography{irny}{}
\bibliographystyle{elsarticle-num}

\end{document}